# The role of carbon layer nitriding in interface modification within Cr/C multilayer nanosystems

A.U. Gaisin[a], A.S. Konashuk[a], A.O. Petrova[a], S.S. Sakhonenkov[a], R.A. Shaposhnikov[b], V.N. Polkovnikov[b], E.O. Filatova[a]

[a] Institute of Physics, St-Petersburg State University, Ulyanovskaya Str. 1, Peterhof, St. Petersburg 198504, Russia

[b] Institute for Physics of Microstructures, Russian Academy of Sciences, Nizhny Novgorod 603087, Russia

## Abstract

Cr/C multilayers are among the most promising material pairs for normal-incidence optics in the soft X-ray “carbon window”. However, at periods of ~2.3 nm chromium–carbon intermixing and carbide formation broaden the interfaces and limit the reflectance. In this work, Cr/C multilayers were fabricated by magnetron sputtering under three regimes: in pure Ar, with $N_2$ added during carbon deposition ($p_{N2} = 5 - 15\%$), and with post-deposition $N_2$ exposure of the carbon layer (surface passivation). The multilayer structures were characterized by X-ray photoelectron spectroscopy (XPS) and X-ray reflectometry at both the Cu Kα line and the operating wavelength of 4.47 nm. Introducing nitrogen during carbon growth monotonically suppresses the $Cr_xC$ component, incorporates nitrogen into the spacer as C–N and C=N–C bonds, induces a $Cr_2N$-related N 1s peak, and inhibits oxidation of the top Cr layer. As the carbon spacer thickens, nitrogen is preferentially retained within the spacer bulk rather than at the metal interface. Although reactive nitridation narrows the interfacial transition regions, it fails to enhance reflectance at 4.47 nm; in contrast, whereas post-deposition passivation boosts reflectance to 18%. These findings demonstrate that the optical benefit of nitrogen is governed by its spatial localization rather than its total amount.

## Introduction

The study of subtle mechanisms in modern cell biology and medicine is impossible without imaging living systems at the nanometer level. Therefore, the main driver of biomedical progress is the creation of super-resolution methods that provide sub-diffraction precision while maintaining cell viability. In this regard, the development of soft X-ray microscopy and spectroscopy reveals unique opportunities for studying nanostructures, biological objects, and materials at the atomic level. Of particular interest is the spectral range known as the “carbon window” (approximately 4.4–6.6 nm). Within this range, X-ray microscopy of biological objects can be performed in a natural aqueous environment (intracellular structures, living cells), providing high contrast between the aqueous environment and carbon cellular structures without prior fixation or staining.

The development of nickel-like soft X-ray lasers using various chemical elements, including tantalum and nickel, has stimulated progress in X-ray microscopy [1–3]. The creation of efficient microscopic and spectrometric systems in this wavelength range directly depends on the availability of multilayer interference structures with a period of about 2.3 nm, optimized for normal incidence geometry. Moreover, such mirror coatings and optical elements are crucial for the development of nanoelectronics and materials science research using soft X-ray radiation [4–8]. Additionally, the use of the “carbon window” is of interest for plasma physics and inertial confinement fusion for the non-contact measurement of the parameters of emitting dense plasma using filters [6,9,10].

For work in the “carbon window” spectral range, multilayer structures based on chromium and carbon (Cr/C) are considered one of the most promising materials pairs [5–7,11,12]. The choice of chromium as the absorber material is due to the optimal values of its optical constants near the carbon K-edge, which provide a high contrast of refractive indices at the interlayer boundaries. However, when moving to systems with a short period, a problem of structural imperfection arises, caused by the intermixing and chemical interaction of materials during deposition. In such structures, this effect becomes critical, as the width of the transition regions becomes comparable to the thickness of the layers themselves.

For example, during the deposition of chromium and carbon layers, chromium carbide phases are actively formed [7,11,12]. The formation of these chemical compounds leads to the broadening of interlayer boundaries, distortion of local optical constants, and, consequently, an increase in X-ray radiation losses due to absorption and scattering. As a result, the reflectance of the multilayer structures deteriorates significantly.

To enhance the reflectivity of multilayer systems, suppressing undesirable interlayer interaction is critical, necessitating the application of interface engineering techniques. Conventional approaches include utilizing thin barrier layers, mitigating roughness, or optimizing the kinetic energy of deposited particles [13–16]. An alternative and advanced method is the modification of the gas medium during the deposition process, in particular, the introduction of reactive gases such as nitrogen [17–20]. The deposition of chromium layers in a nitrogen atmosphere can lead to the formation of chromium nitrides (CrN, $Cr_2N$) at the interfaces, which impedes, but does not entirely prevent, carbide formation. However, a negative aspect of reactive sputtering of chromium in a nitrogen atmosphere is a drop in the X-ray optical contrast between the chromium nitride and carbon layers due to the decrease in the real part of the refractive index ($\delta$) of the absorber. In turn, during carbon deposition in a nitrogen atmosphere, nitrogen implantation reduces in the absorption coefficient of the spacer layer, which is beneficial for reflectivity.

Despite the evident potential of nitriding, the phase formation mechanisms at Cr/C interfaces during deposition in a nitrogen-containing environment have been scarcely investigated. To address this, the work comprehensively investigates the chemical composition and phase state of the interfaces in Cr/C multilayer structures by X-ray photoelectron spectroscopy (XPS). We focus on a comparative analysis of multilayer periodic structures formed by sputtering in an inert argon atmosphere versus carbon deposition in a reactive nitrogen-doped atmosphere. This clarifies the role of nitriding in interface modification, guiding the development of highly reflective X-ray mirrors for the “carbon window” wavelength range. The issue of passivating the layers with nitrogen is also being discussed. In our paper [19],we compared the processes of nitrogen passivation and synthesis in a nitrogen environment for chromium and scandium layers within the multilayer systems. It was established that, during passivation, nitrogen interacts with the surface of the scandium film to form a compound $ScN_x$, whereas it does not interact with the chromium layer at all.

## Experimental Details

All samples were synthesized by direct-current magnetron sputtering using two deposition systems at the Institute for Physics of Microstructures of the Russian Academy of Sciences [12,19], which were comparable in their principal operating parameters. Each system was equipped with four planar magnetron sources, allowing up to four different materials to be deposited during a single synthesis cycle. The residual gas pressure was maintained at approximately $1 \times 10^{-5}$ Pa, thereby minimizing the incorporation of impurities, primarily oxygen and water vapor, into the growing films; the residual-gas composition also affected the cathode voltage required to sustain the plasma discharge. The target-to-substrate distance was 75–80 mm, and during deposition the substrate holder rotated slowly about the central axis of the system and rapidly about its own axis. High-purity Ar (99.999%) was introduced into the vacuum chamber through a gas-flow controller that maintained a stable gas flow from the cylinder, and sputtering was typically performed at an Ar pressure of approximately 0.3 Pa. The available operating ranges were 100–2000 mA for the discharge current and 100–500 V for the discharge voltage, which under these conditions yielded typical deposition rates of 0.1–1.0 nm/s.

Multilayer samples were loaded into and removed from the main chamber through a dedicated load-lock chamber isolated from the deposition chamber by a gate valve. This arrangement preserved the high vacuum required for the fabrication of high-reflectivity multilayer coatings and minimized exposure of the targets to air. After the main chamber had been vented to atmospheric pressure, approximately one day was required to recover a residual gas pressure of about $1.3 \times 10^{-5}$ Pa.

High-purity polished Si(100) substrates, $25 \times 25$ $mm^2$ in size and with a root-mean-square surface roughness of approximately 0.2 nm, were cut from the same circular wafer and used for all samples. The sample set comprised C, Cr and $CrN_x$ reference films, an ultrashort-period Cr–C reference structure, $[Cr/C]_n$, $[Cr/C{:}N]_n$ and $[Cr/C_{pass}]$ periodic multilayer structures, where $n$ is the number of periods. For the main multilayers, the nominal period $d = t_{Cr} + t_c$ varied from 1.4 to 4.0 nm, the thickness ratio $\Gamma = t_{Cr}/d$ ranged from 0.27 to 0.65, and $n$ ranged from 20 to 300.

During growth of the Cr/C multilayers, the substrate passed sequentially over the magnetrons equipped with the Cr and C targets. A uniform lateral distribution of the deposited material flux was achieved using shaped diaphragms mounted on dedicated shields between the targets and the substrate, while lateral uniformity of the multilayer period was achieved by varying the velocity at which the substrate passed over the corresponding target. For the multilayers prepared without nitrogen, the C target was sputtered at a discharge current of 800 mA and a voltage of 300–320 V, whereas the Cr target was sputtered at 160–360 mA and 290–320 V. The carbon target consisted of spectrally pure amorphous graphite-like carbon with a micro/nanocrystalline structure, and Ar was used as the working gas at a pressure of 0.17–0.25 Pa.

Nitriding and passivation were carried out by injecting nitrogen into the synthesis chamber either during material deposition or after it, in the latter case corresponding to passivation of the surface of the grown layer. High-purity $N_2$ (99.998%) was introduced through a gas-flow controller analogous to that used for Ar, and varying the opening of the controller valve changed the $N_2$ partial pressure in the Ar–$N_2$ gas mixture. Custom software developed at the Institute of Physics of Microstructures enabled either a continuous $N_2$ supply or time-programmed injection at selected stages of the deposition cycle, so that either both target materials or only selected layers could be sputtered in the Ar–$N_2$ mixture. The nitrogen content in the working-gas mixture was calculated as

$$p_{N2} = \frac{p_{N2}}{p_{N2} + p_{Ar} + p_{res}} \times 100\%$$

where $p_{res}$ is the partial pressure of residual gases, and $p_{Ar}$ and $p_{N2}$ are the partial pressures of Ar and $N_2$, respectively. Under the deposition conditions used here, $p_{res}$ was negligibly small compared with the working-gas pressure.

For the nitrogen-modified multilayers, the C target was sputtered at 800 mA and approximately 300 V, whereas the Cr target was sputtered at 330–350 mA and 290–295 V. The total working pressure was maintained at approximately 0.25 Pa and the nitrogen fraction was varied from 5% to 15%. $N_2$ was introduced only during deposition of the carbon-containing layer, while the chromium layers were deposited in an inert Ar atmosphere. For the $CrN_x$ reference films, the Cr target was sputtered at 475–1000 mA and 265–300 V; depending on the nitrogen supply regime, the total working pressure ranged from 0.2 to 0.3 Pa and the nitrogen fraction was 10–20%.

The ultrashort-period $[Cr (0.2 nm)/C (0.2 nm)]_n$ reference structures were additionally annealed at 300 °C for 1 h under vacuum at a residual gas pressure of approximately $1.3 \times 10^{-4}$ Pa in order to promote further intermixing of the ultrathin Cr and C layers and thereby obtain a more homogeneous Cr–C material.

The chemical states of the elements were characterized by X-ray photoelectron spectroscopy using two instruments, a Thermo Scientific NEXSA G2 Surface Analysis System at the Centre for Physical Methods of Surface Investigation, Research Park of Saint Petersburg State University, and an ESCA laboratory module at the NANOPES station of the National Research Center Kurchatov Institute. Both instruments employed monochromated Al K$\alpha$ radiation ($h\nu = 1486.6$ eV), the samples were electrically grounded during the measurements, and no additional charge compensation was applied. The inelastic background was described using a universal U2 Tougaard function, and the analyzer pass energies were selected to obtain comparable full widths at half maximum for the XPS peaks recorded on the two instruments.

The reflection characteristics of the synthesized structures were measured both in the hard X-ray range ($\lambda = 0.154$ nm) using a Panalytical X'Pert PRO four-crystal diffractometer and at the operating wavelength of $\lambda = 4.47$ nm using a laboratory reflectometer equipped with a grazing-incidence grating monochromator providing a spectral resolution better than 0.012 nm. The reflectivity curves were fitted using the Parratt recursion with the Névot–Croce [21] interface factor as implemented in the *refnx* Python package [22]. The individual layers in all multilayers remained amorphous: no crystalline reflections were detected in the Cu K$\alpha$ diffraction patterns of the Cr/C, Cr/C:N and $Cr/C_{pass}$ samples.

## Results and Discussion

### *X-ray photoelectron spectroscopy*

To ensure the reliability of phase identification and quantitative X-ray photoelectron spectroscopy analysis of carbon- and chromium-based multilayer periodic structures deposited in a nitrogen-reactive environment, reference films containing chromium carbides and nitrides were synthesized. The critical need to create custom thin-film standards, rather than using commercial powder standards, is due to the high susceptibility of the latter to uncontrolled deep oxidation upon contact with the ambient atmosphere. The presence of surface oxides and hydroxides ($Cr_2O_3$, $Cr(OH)_3$) on the investigated samples leads to a strong overlapping of components in the Cr 2p spectra with the signals of carbide and nitride phases [23–25]. This makes the mathematical deconvolution of spectra for complex multiphase systems highly ambiguous and subjective [26,27]. Synthesizing reference samples under conditions similar to the deposition of target coatings guarantees phase purity and the absence of atmospheric contamination [28,29]. Below, the XPS study results of the synthesized reference samples are presented and discussed, forming a reliable spectral baseline for the subsequent precise interpretation of the chemical states of elements in the studied complex Cr-C-N structures.

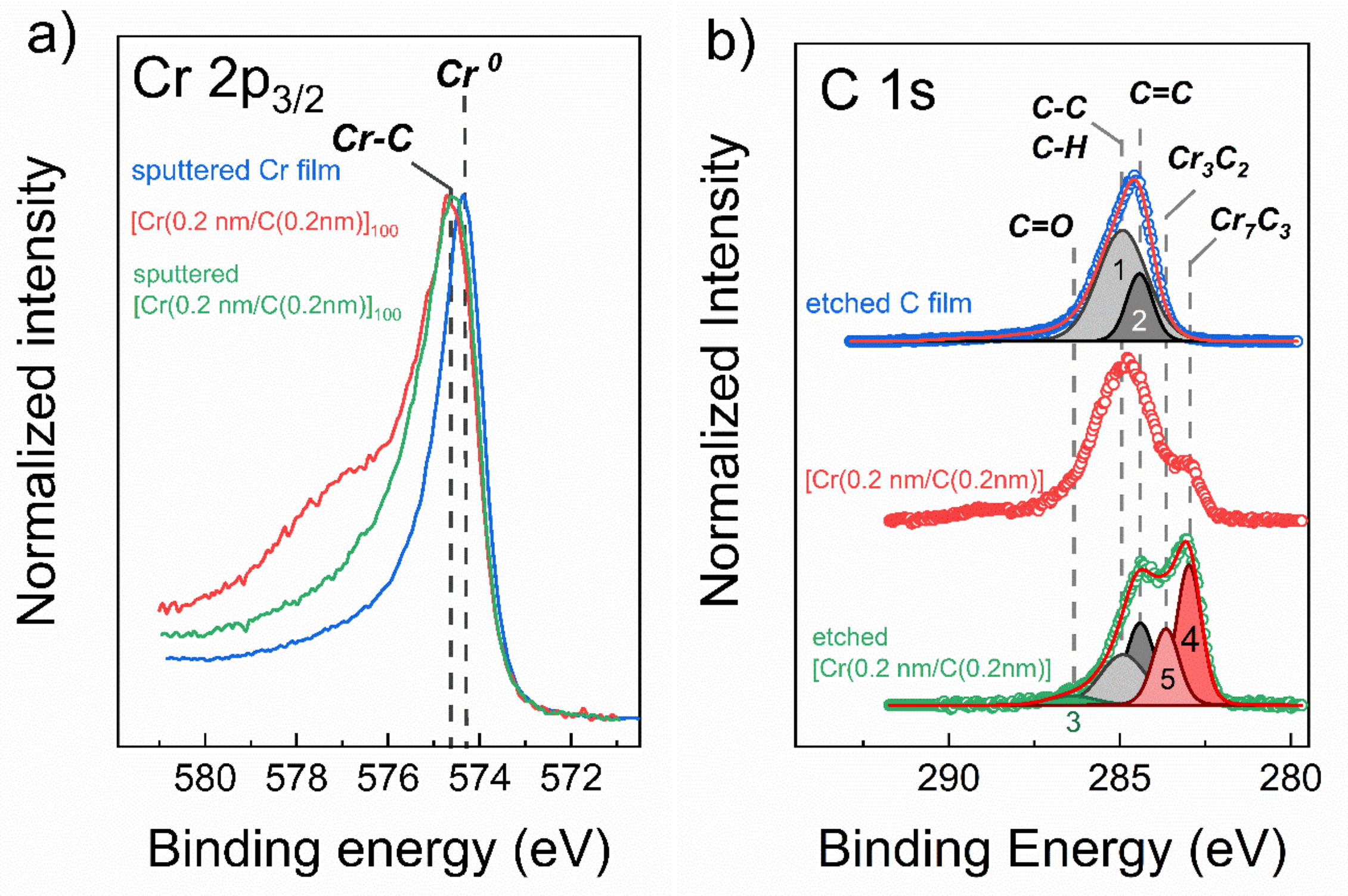

**Figure 1.** Cr $2p_{3/2}$ (a) and C 1s (b) XPS spectra measured for the reference $[Cr(0.2 nm)/C(0.2 nm)]_{100}$ structure before and after argon ion beam etching, as well as for the reference chromium and carbon films (with thicknesses of about 100 nm) after argon ion beam etching of the surface. Cr $2p_{3/2}$ and C 1s spectra are normalized to the intensity of the main peak. The decomposition of the C 1s spectra of the reference samples is also presented.

To obtain chromium–carbon compounds synthesized by magnetron sputtering, a multilayer nanostructure $[Cr(0.2 nm)/C(0.2 nm)]_{100}$ was formed. To completely mix the components, the sample was annealed at 300° C for 1 hour in vacuum. To remove surface carbon contamination as well as oxides and hydroxides, the samples were additionally analyzed after etching with a high-energy argon ion beam (angle 30°, E = 2000 eV, t = 300 s).

To identify the characteristic variety of carbide phases and determine corresponding binding energies, the Cr $2p_{3/2}$ and C 1s X-ray photoelectron spectra of ultrashort-period $[Cr\ (0.2\ nm)/C\ (0.2\ nm)]_{100}$ multilayer system were measured before and after argon ion beam etching (Figure 1). Only the 3/2 component of the Cr 2p doublet is shown in the figure. Analyzing this single component is sufficient, as the spin–orbit splitting of the Cr 2p doublet (~9.6 eV) significantly exceeds the maximum possible chemical shift. Furthermore, the Cr $2p_{1/2}$ region is omitted because it suffers from substantial lifetime broadening (Coster–Kronig effect) and provides redundant chemical information compared to the Cr $2p_{3/2}$ peak. A comparative analysis of the Cr $2p_{3/2}$ spectra for a reference chromium film and a reference $[Cr/C]_{100}$ structure (Figure 1a) reveals significant broadening of the main peak of the reference structure as well as a shift toward higher binding energies compared to the peak for elemental chromium. After the removal of surface chromium oxides and hydroxides by argon ion-beam etching, the position and full width at half-maximum (FWHM) of the peak in the spectrum of $[Cr\ (0.2\ nm)/C\ (0.2\ nm)]_{100}$ system remain unchanged. According to the literature data (Table 1), the shape and energy position of this peak indicate the formation of a Cr–C chemical bond.

**Table 1.** Literature data on binding energies of characteristic lines in X-ray photoelectron spectra of Cr–C system phases.

| Phase/Compound | Sample | Binding Energy, eV | | Ref. |
| --- | --- | --- | --- | --- |
| | | **Cr $2p_{3/2}$** | **C 1s** | |
| Cr | bulk | 574.3 | | [24] |
| Cr | bulk | 574.7 | | [30] |
| Cr | powder | 574.4 | | [31] |
| Cr | surface layer on untreated 316L; line reported as Cr 2p | 573.8 | | [32] |
| Cr / Cr–C solid solution† | film; sample A, <8 at.% C | 574.5 | 284.6 | [33] |
| Cr | film; samples B/C, 9–20 at.% C | 574.4 | | |
| Cr (residual powder) | coating on diamond; 630/650 °C | 575.15 | | [34] |
| $Cr_7C_3$ | foil | 574.5 | 283.0 | [24] |
| $Cr_7C_3$ | film | 574.2 | 282.8 | [35] |
| $Cr_7C_3$ | powder | 574.6 | 283.8 | [31] |
| $Cr_7C_3$ (major) + $Cr_{23}C_6$ (minor)† | film; 0.5 keV Ar+ etched | 574.52 | 283.1 | [36] |
| a-$Cr_7C_3$† | film; after 220 s of 1 keV Ar+ cleaning | 574.0 | 282.8 | [37] |
| $Cr_7C_3$ | surface layer on 316L; 20/30 min carburization | 574.7 | 283.8 | [32] |
| $Cr_7C_3$† | coating on diamond; 630/650 °C | 574.26 | 283.1 | [34] |
| $Cr_3C_2$ | bulk | 575.1 | 283.5 | [30] |
| $Cr_3C_2$† | nanocapsules | 574.5 | 282.2 | [38] |
| $Cr_3C_{2-x}$† | nanoparticles; unirradiated | 576.1 | | [39] |
| $Cr_3C_2$ / $Cr_{23}C_6$† | surface layer on 316L; 20/30 min carburization | 575.8 | 286.7 | [32] |
| $Cr_{23}C_6$† | film; samples B/C, 9–20 at.% C | | 282.6 - 283.0 | [33] |
| a-$Cr_xC$ | film; 24-83 at.% C | 574.5 - 574.9 | 282.9 | [40] |
| a-$Cr_xC$ + nc-$Cr_yC$ † | film; 19–69 at.% C | | 283.0 | [41] |
| **Notes** | | | | |
| †The phase or component assignment is ambiguous, refers to an unresolved phase mixture, or contains an internal contradiction in the source article.<br>An empty cell indicates that the numerical value is not provided | | | | |

Figure 1b shows the C 1s spectra of the reference $[Cr(0.2\ nm)/C(0.2\ nm)]_{100}$ structure before and after argon ion beam etching. The spectrum of the reference carbon film after argon ion beam etching is also shown in the figure. Analysis of the decomposed spectrum of the reference carbon film reveals three components in the spectrum. Component 2, located in the energy range of 284–284.5 eV, corresponds to the C=C bond, which is characteristic of graphite-like carbon with $sp^2$ hybridization [42]. In the energy range of 284.8–285.3 eV, component 1 arises from $sp^3$-hybridized carbon (C–C and C–H bonds) associated with structural defects and adventitious carbon. Furthermore, in the 285.4–286 eV range, the primary contribution to the intensity of peak 2 comes from carbon atoms single-bonded to oxygen, such as hydroxyl (C–OH) and epoxy/ether (C–O–C) groups (or β-shifted carbons adjacent to carboxyl groups, C–COOH).

According to [43–45], we attribute component 3 (binding energy of 286.5–287.3 eV) to single C–O bonds, which may exist directly on the surface of $sp^2$ - hybridized carbon in the form of epoxide groups (C–O–C). While C–OH groups typically appear within the same energy range, their significant preservation is unlikely due to the surface etching treatment. The observed spectral behavior agrees well with that of amorphous carbon, where $sp^2$ and $sp^3$ components strongly overlap. Consequently, the energy position of component 2 (~284.3–285.3 eV) shifts depending on the $sp^2$ / $sp^3$ fraction.

Analysis of the C 1s XPS spectrum of the $[Cr\ (0.2\ nm)/C\ (0.2\ nm)]_{100}$ system reveals a low binding energy shoulder attributed to the formation of chromium carbide. Regarding the most probable stoichiometry of the carbides formed during sequential layer deposition, one should examine the interface formation energy in Cr–C systems. This energy is defined as the difference between the total DFT energy of the interface — calculated using the generalized gradient approximation (GGA) for the exchange-correlation functional [46] — and the energies of the corresponding bulk phases or chemical reservoirs, normalized to the interface area. The formation energy is calculated as the difference between the total energy of the compound and the sum of the energies of its constituent elements in their standard (equilibrium) states[47]:

$$\Delta E_f = E(Cr_xC_y) - x \cdot \mu_{Cr} - y \cdot \mu_C$$

where:

- $E(Cr_xC_y)$— total DFT energy of the calculated compound unit cell (usually normalized per atom, in eV/atom).
- $x, y, z$— the number of atoms of the respective elements in the unit cell.
- $\mu$—chemical potentials of pure elements (energy per atom in their most stable allotropic form).

The formation energies of $Cr_7C_3$ and $Cr_3C_2$ carbides are −8.6 kJ/mol and −8.4 kJ/mol, respectively [47,48]. Because these calculations do not account for the kinematics of incident particles or substrate non-idealities (dislocations, stresses, roughness), the formation of both carbide phases can be expected at the Cr/C interface [11].

Figure 1b shows the experimental C 1s spectrum of the $[Cr(0.2\ nm)/C(0.2\ nm)]_{100}$ system after argon ion beam etching, along with its peak fitting result. The experimental spectrum is well described by a model comprising three main peaks (1-3) supplemented by low-binding-energy components 4 and 5. Peaks 4 and 5, located at binding energies of 283.0 eV and 283.6 eV can be attributed to the emerging $Cr_7C_3$ and $Cr_3C_2$ phases, respectively. This interpretation is in good agreement with published literature data (Table 1).

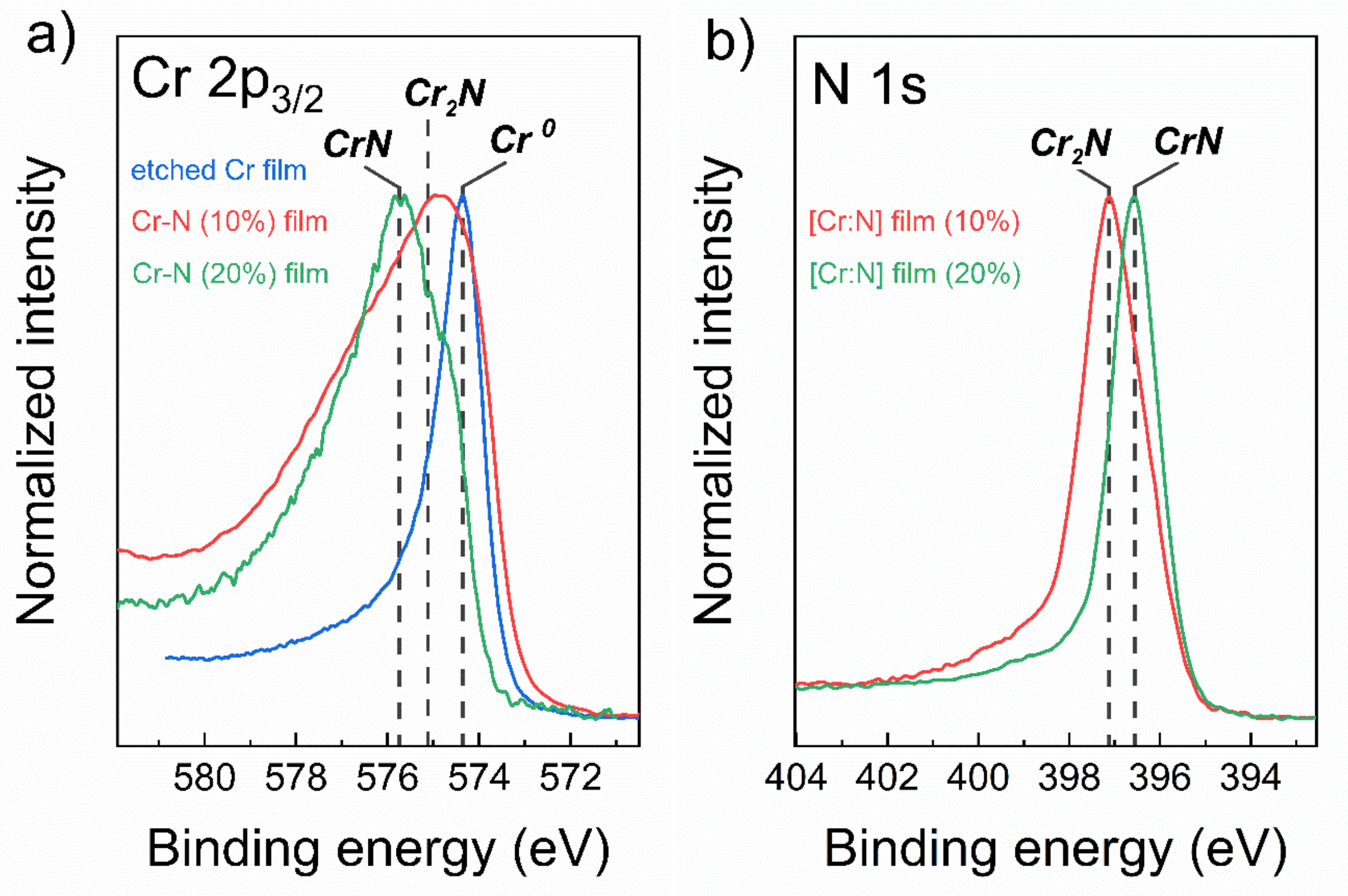

**Figure 2.** Cr $2p_{3/2}$ (a) and N 1s (b) XPS spectra of nitrided Cr-films at $N_2$ fractions in the working gas of 10% and 20% and reference elemental-Cr film after $Ar^+$-etching. Cr $2p_{3/2}$ and N 1s spectra are normalized by the intensity of the main peak.

The standard energy of formation of the most stable *fcc* phase of chromium nitride (CrN) is −144.5 kJ/mol [47,48]. At the same time, as demonstrated in [49–52], the phase composition of the coatings can be controlled along the Cr → $Cr_2N$ → CrN sequence by varying the nitrogen flow rate and/or its partial pressure. To fabricate reference samples dominated by the $Cr_2N$ or CrN phases, the filmswere synthesized via reactive magnetron sputtering at nitrogen fractions in the gas mixture of 10% and 20%, respectively. Figure 2 shows the Cr $2p_{3/2}$ and N 1s spectra of chromium films deposited by reactive sputtering at nitrogen partial pressure of 10% and 20% in the chamber. Analysis of the spectra reveals that the main peak in the Cr $2p_{3/2}$ spectrum for the Cr –N (10%) film is broadened and shifted toward higher binding energies compared to the corresponding peak of the metallic chromium reference sample. In the spectrum of the Cr–N (20%) film, the formation of a peak is observed at an even higher binding energy value of 575.8 eV. According to [50], this evolution of the Cr 2p spectra as a function of nitrogen partial pressure is attributed to the preferential formation of the $Cr_2N$ phase at a 10% nitrogen content in the reactive atmosphere, followed by a transition to the predominant formation of chromium nitride (CrN) as the nitrogen partial pressure increases to 20%. The conclusions drawn from the analysis of the Cr $2p_{3/2}$ spectra are supported by the data obtained for the N 1s line. In Figure 2b, the positions of the main peak’s characteristic of the $Cr_2N$ (10%) and CrN (20%) films are significantly shifted relative to each other. Their positions—397.1 eV and 396.6 eV, respectively — are in good agreement with literature data (Table 2) and indicate the predominant formation of $Cr_2N$ in the Cr-N (10%) sample and chromium nitride CrN in the Cr–N (20%) sample. It should be noted that the N 1s peak of the CrN compound is generally characterized by a lower binding energy. This is confirmed by numerous studies demonstrating that an increase in the nitrogen content in $CrN_x$ is accompanied by a decrease in the N 1s binding energies.

**Table 2.** Literature data on binding energies of characteristic lines in X-ray photoelectron spectra of phases in the Cr–N system.

| Phase/Compound | Sample | Binding Energy, eV | | Ref. |
| --- | --- | --- | --- | --- |
| | | **Cr $2p_{3/2}$** | **N 1s** | |
| Cr | calculated | 574.1 | | [23] |
| Cr | sputtered film | 574.3 | | [25] |
| Cr | sputtered film | | | [50] |
| Cr | bulk | 574.2 | | [53] |
| Cr | bulk | 574.6 | | [54] |
| $CrN_{0.54}$ | reactive sputtered film | 574.8 | 397.7 | [50] |
| $Cr_2N$ | bulk | 574.9 | 397.4 | [53] |
| $Cr_2N$ | bulk metal substrate with implanted N ions | 574.8 | 397.2 | [54] |
| $CrN_{0.98}$ | reactive sputtered film | 575.4 | 397.5 | [50] |
| CrN | calculated | 575.6 | 396.6 | [23] |
| CrN† | reactive sputtered film | 575.6 | 396.8 | [25] |
| CrN | bulk metal substrate with implanted N ions | 575.8 | 396.4 | [54] |
| CrN | bulk | 575.7 | 396.8 | [53] |
| CrN† | bulk | 574.5 | 397.2 | [55] |
| CrN | powder | 575.8 | 396.7 | [56] |
| **Notes** | | | | |
| †The phase or component assignment is ambiguous, refers to an unresolved phase mixture, or contains an internal contradiction in the source article. | | | | |

## *Nitriding*

Before analyzing the photoelectron spectroscopy data, it is important to justify the choice of deposition technique - specifically, why the multilayer structures were fabricated via reactive sputtering of a carbon target in a nitrogen atmosphere (to form amorphous carbon nitride, a-$CN_x$) rather than sputtering a chromium target to synthesize CrN. The primary reason lies in the optical properties of the resulting films. Nitrogen incorporation reduces the mass density of both carbon and chromium layers, which produces opposite effects within the multilayer system from the optical contrast point of view. As demonstrated by M. P. Johansson et al. [57], introducing nitrogen into the carbon matrix disrupts the dense packing of $sp^2$ and $sp^3$ hybridized carbon atoms. This results in a more open amorphous network with a lower density (~1.8–2.2 $g/cm^3$ compared to ~2.2–3.0 $g/cm^3$ for dense a-C). Near the carbon K X-ray absorption edge, this reduced density decreases the absorption coefficient within the spacer layer, thereby improving the overall efficiency of the structure. Nitridation of chromium similarly reduces its density compared to the dense crystalline metal. This lowers the real part of the refractive index $\delta$, critically degrading the optical contrast ($\Delta\delta$) at the layer interfaces and, consequently, reducing the reflectance of the entire multilayer [7].

Secondly, the reactive sputtering process of carbon is technologically much more stable and predictable for forming ultrathin (sub-nanometer) layers. Reactive sputtering of chromium is characterized by a strong process hysteresis and rapid target poisoning [52], which makes precise thickness control and period reproducibility in a multilayer structure with ultrathin layers extremely difficult. Finally, despite its metastable state, the amorphous a-$CN_x$ phase [58] can act as an effective passivation barrier. The incorporation of nitrogen into the carbon matrix can potentially create a chemically inert layer that prevents the thermodynamically favorable interaction of the base layer material, as demonstrated in co-reactive sputtering studies of both the absorber material and carbon [18,19,59,60].

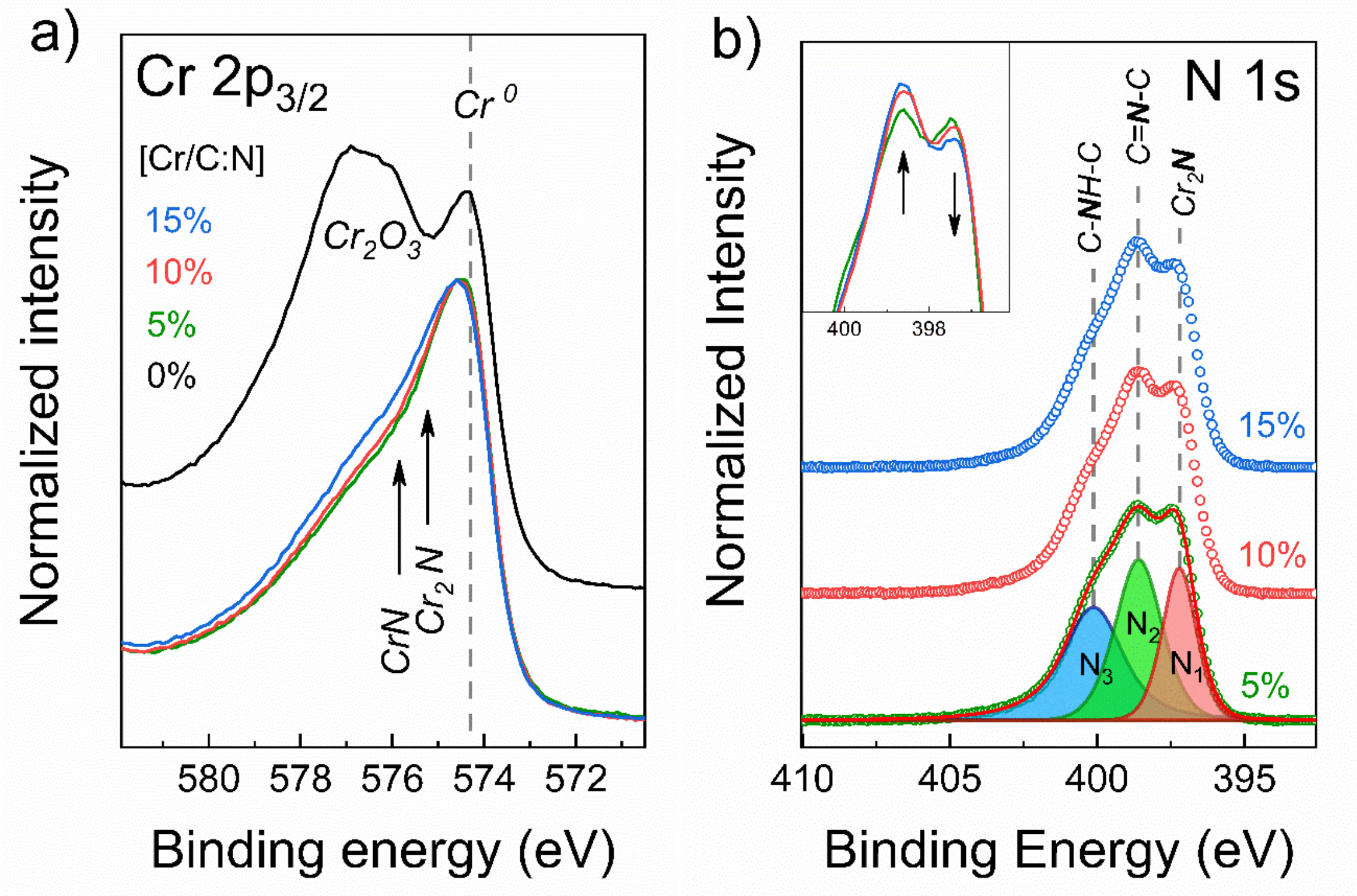

**Figure 3.** XPS Cr $2p_{3/2}$ (a) and N 1s (b) spectra of $[Cr (1.3 nm)/C (1.1 nm)]_{20}$ multilayer systems with 5–15% nitriding (denoted [Cr/C:N] at figure for conciseness) as well as the Cr $2p_{3/2}$ spectrum of the undoped system (labeled as 0%). The Cr $2p_{3/2}$ spectra are normalized to the intensity of the main peak, and the N 1s spectra are normalized to the integrated intensity after subtracting the inelastic background (U2 Tougaard) of scattered electrons that means a normalization to the effective number of nitrogen atoms. Panel (a) shows the reference positions of the Cr $2p_{3/2}$ lines for $Cr_2N$, CrN and elemental-Cr (Table 2). The spectra in panel (b) are shifted along the vertical axis for better visibility, whereas the spectra in the inset are not shifted.

Figure 3a shows the Cr $2p_{3/2}$ XPS spectra of the nitrided $[Cr (1.3 nm)/C (1.1 nm)]_{20}$ multilayer structures as a function of nitrogen partial pressure (5–15%). All spectra are normalized to the intensity of the main peak. The Cr and C layer thicknesses are identical across all samples (within 0.01 nm), with carbon serving as the topmost layer in all cases. According to the literature data presented in Table 1, the reference binding energies of the Cr $2p_{3/2}$ peak for metallic chromium and chromium carbides nearly coincide, differing by no more than 0.2 eV. These reference positions overlap with the main peak in the Cr $2p_{3/2}$ spectra of all studied samples, indicating a dominant contribution from metallic Cr and/or $Cr_xC$. A pronounced $Cr_2O_3$ band is clearly observed in the spectrum of the non-nitrided system, which indicates the oxidation of the top chromium layer by atmospheric oxygen diffusing through the thin C overlayer. In contrast, the spectra of all nitrided systems exhibit only an extended shoulder in place of this oxide band, showing nearly identical shapes and peak positions (Figure 3a). According to Table 2, the binding energy of this oxide band overlaps with the reference positions for $Cr_2N$ and CrN. Thus, the line shape of the Cr $2p_{3/2}$ spectra for the nitrided systems indicates suppressed oxygen diffusion through the nitrogen-doped carbon layer and/or surface passivation of the Cr layer via the formation of $Cr_2N$, which is further confirmed by the N 1s spectral analysis below.

Figure 3b shows the N 1s XPS spectra of the $[Cr (1.3\ nm)/C (1.1\ nm)]_{20}$ multilayer systems with 5–15% nitriding, normalized to the integrated intensity after subtracting the background. Thus, all N 1s spectra are scaled to approximately the same nitrogen atom concentration, while the chromium and carbon layer thicknesses are nearly identical for all samples. Therefore, the redistribution of the intensity of individual peaks reflects the relative redistribution of the concentration of nitrogen atoms in different chemical states. The shape of all N 1s spectra is qualitatively repeated from sample to sample: two peaks and a shoulder on the high binding energy side can be distinguished.

The decomposition into the minimum required number of components is shown for the sample with a nitrogen partial pressure of 5%; for the remaining samples, the N 1s spectra were described by the same set of components, with the intensity of component $N_2$ increasing relative to component $N_1$ as the nitrogen partial pressure increased. According to the literature data (Table 2), the position of component $N_1$ at 397.2 eV corresponds to the formation of $Cr_2N$ at the interfaces as a result of nitridation of the system. The components $N_2$ at 398.6 eV and $N_3$ at 400.1 eV generally characterize the formation of C–N moieties [23,27]. Different specific interpretations can be proposed based on nearly the same binding energies of N 1s components in literature. For C-N films or 3D-nitrided carbon objects [61,62] the positions of $N_2$ and $N_3$ components correlate well with nitrogen bonded to $sp^3$ and $sp^2$ carbon, respectively. In case of nitrogen-modified graphite/graphene-like objects [63–65] $N_2$ corresponds to C=N-C moieties in pyridine-like rings; $N_3$ may reflect a superposition of N-sites in pyrrole/diazine structures and N substituting C in graphite planes. The latter version is reflected in the caption of components in Figure 3b. In any case, the experimental N 1s spectra in Figure 3b show that the a-C matrix becomes saturated with N-sites, with only a slight increase in the proportion of N–C ($sp^3$) sites/pyridine-like C=N–C moieties relative to $Cr_2N$.

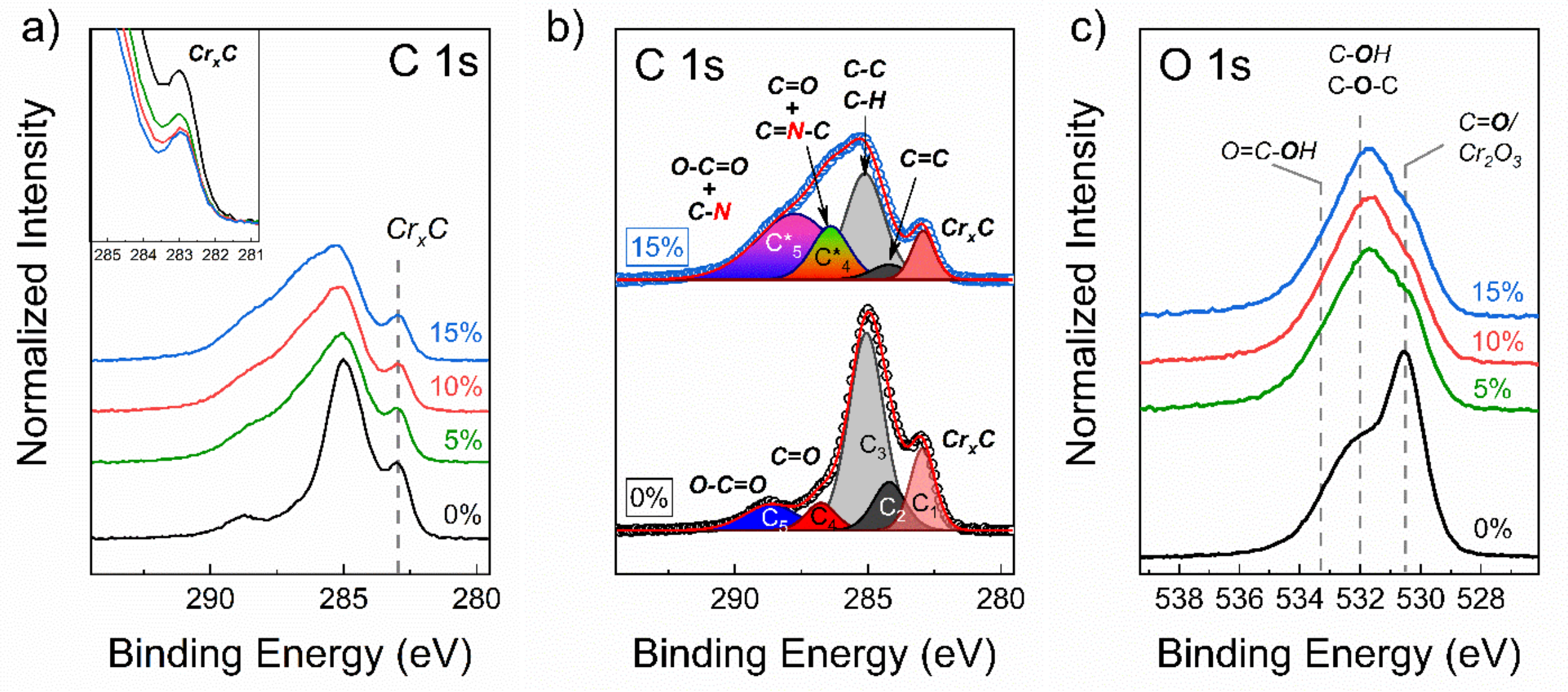

**Figure 4.** XPS C 1s (a,b) and O 1s (c) spectra of $[Cr (1.3 nm)/C (1.1 nm)]_{20}$ multilayer systems with 0–15% nitrogen doping. All spectra are normalized to the integrated intensity after inelastic background subtraction (using the U2 Tougaard function) and shifted vertically for clarity. The inset in panel (a) shows an enlarged view of the $Cr_xC$ component region in the C 1s spectra without vertical shifting.

Figure 4a shows the C 1s spectra of the $[Cr (1.3 nm)/C (1.1 nm)]_{20}$ multilayer structures as a function of nitrogen partial pressure (0–15%), while Figure 4b illustrates a typical peak deconvolution for the two limiting nitrogen partial pressures of 0% and 15% (the same fitting model was applied to the remaining samples). All C 1s spectra exhibit a $C_1$ component at a binding energy of 282.9 eV, which corresponds to chromium carbide, $Cr_xC$ (Table 1). In the spectra normalized to the integrated intensity, the contribution of this component decreases monotonically with increasing nitrogen content, as clearly illustrated in the inset to Figure 4a. The main contribution to the C 1s spectral envelope comes from the $C_3$ (285.0 eV) and $C_2$ (284.2 eV) components, attributed to C–C/C–H and C=C bonds, respectively [26].

Of particular interest is the analysis of the high-binding-energy components $C_4/C^*_4$ and $C_5/C^*_5$. In the pristine (un-nitrided) system, the $C_4$ (286.8 eV) and $C_5$ (288.6 eV) components correspond to oxygen-containing C–O and O–C=O bonds, respectively [26]. Notably, the C 1s spectra of all nitrided systems feature a pronounced high-energy shoulder, whose intensity increases monotonically with the nitrogen partial pressure. At the same time, the O 1s spectra of the nitrided systems (Figure 4c) are virtually identical in shape and show no increase in the intensity of the components associated with C=O and O–C=O [23,63,66].Thus, the appearance of a shoulder on the high-binding-energy side of the C–C/C–H peak in the C 1s spectra of nitrided systems should be attributed specifically to the formation of C–N bonds. Indeed, according to the previous studies [27,62,63,66] the C 1s components associated with C=N–C moieties in pyridine-like rings and C–N sites in graphite-like structures are located at binding energies of approximately 286 and 288 eV, respectively. Consequently, due to the close proximity of the C=O / C=N–C and O–C=O / C–N component positions, the $C_4$ and $C_5$ peaks in the deconvolution of the C 1s spectra of nitrided systems generally represent a superposition of these signals. Ultimately, a combined analysis of the C 1s and O 1s spectra reveals a monotonic increase in the content of C=N–C and C–N sites, accompanied by a decreasing contribution of $Cr_xC$ states in the nitrided systems as the nitrogen partial pressure increases.

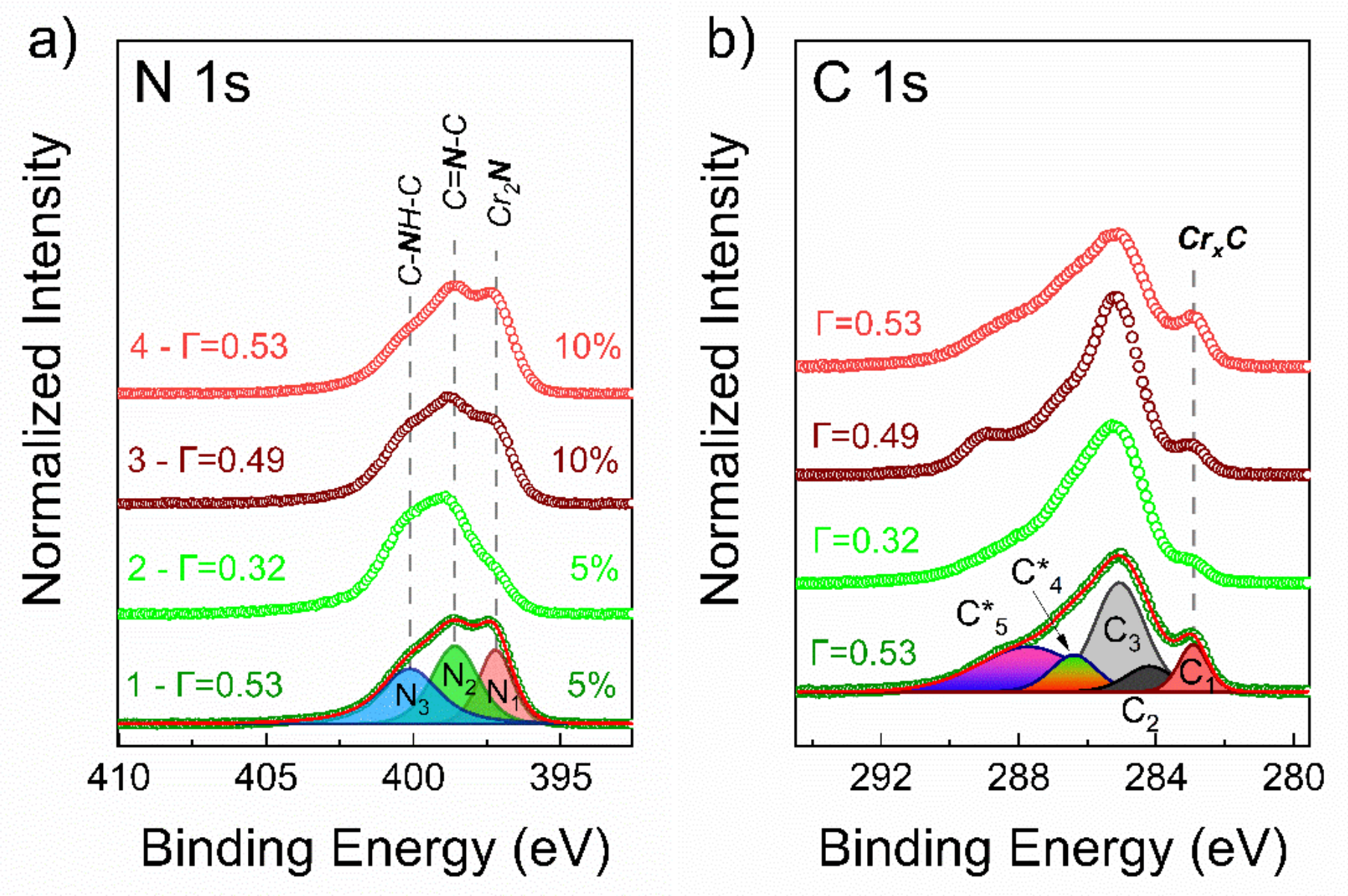

**Figure 5.** N 1s (a) and C 1s (b) XPS spectra for [Cr/C:N] multilayer systems with different ratio $\Gamma = \frac{d_{Cr}}{d}$ at two different nitrogen partial pressure of 5% and 10%: 1 – $[\text{Cr 1.25 nm / C 1.11 nm}]_{20}$ 5%; 2 – $[\text{Cr 1.21 nm / C 2.57 nm}]_{200}$ 5%; 3 – $[\text{Cr 1.24 nm / C 1.29 nm}]_{20}$ 10%; 4 – $[\text{Cr 1.27 nm / C 1.12 nm}]_{20}$ 10%. All spectra are normalized to the integral intensity after inelastic background subtraction and shifted vertically for clarity.

Figure 5a shows the N 1s XPS spectra of the $[\text{Cr/C:N}]_n$ multilayer systems as a function of the parameter $\Gamma = \frac{d_{Cr}}{d}$ at a nearly constant chromium layer thickness, that is, essentially as a function of the carbon layer thickness. All spectra can be deconvoluted into three components ($N_1$, $N_2$, and $N_3$), the chemical nature of which was discussed above. A representative peak deconvolution is shown in Figure 5a for the $[\text{Cr(1.25 nm)/C(1.11 nm)}]_{20}$ system deposited at $P_{N2}$=5%. Notably, comparing systems with identical nitrogen doping concentrations but different carbon layer thicknesses demonstrates that, at a constant nitrogen partial pressure, increasing the carbon layer thickness enhances the relative contributions of the $N_2$ and $N_3$ components (corresponding to nitrogen atoms incorporated into the carbon matrix) while reducing that of the $N_1$ component (corresponding to nitrogen bonded to chromium). This trend is most pronounced in the $[Cr (1.21\ nm)/ C (2.57\ nm)]_{200}$ system, which possesses the greatest carbon layer thickness.

Since the layer thicknesses in the corresponding pairs of multilayer systems differ significantly, further analysis requires accounting for the differences in peak intensity attenuation caused by the inelastic scattering of photoelectrons [67–69]. The transmission factor $F$ (by which the intensity should be multiplied) for component $N_1$ in the N 1s spectra was calculated using Eq. (1), which accounts for the periodic multilayer structure. To simplify the calculations, chromium nitride was assumed to be uniformly distributed throughout the thickness of the chromium layers. Notably, the assumption of whether chromium nitride is uniformly distributed or concentrated near the interfaces has a negligible effect on the results, as the $F$ values for all multilayer systems change proportionally. The inelastic mean free paths in the chromium and carbon layers were calculated using the TPP-2M formula [70,71]. The calculated values of F and experimental intensities normalized to corresponding values of F are summarized in Table 3. Such normalization provides a possibility of direct comparing the intensities of $N_1$ components for different multilayer systems bringing them to the same effective thicknesses of Cr and C layers, respectively. As follows from the Table 3 the normalized intensity of component $N_1$ decreases with increasing carbon layer thickness for the systems with the same nitrogen partial pressure. Thus, it is reasonable to assume that the formation of chromium nitride is suppressed during the nitriding of systems with thicker carbon layers with this effect becoming more pronounced as the carbon layer thickness increases. Component $C_1$ in the C 1s spectra, associated with the formation of $Cr_xC$, exhibits similar behavior. With an increase in the carbon layer thickness at a fixed nitriding concentration, the intensity of the $Cr_xC$ component decreases much more sharply than can be explained solely by the enhanced inelastic scattering of photoelectrons. The corresponding normalized experimental intensities of the $Cr_xC$ components are listed in Table 3. Due to the negligible difference in the inelastic mean free paths of the C 1s and N 1s photoelectrons, the theoretical factors F calculated using Eq. (2), when rounded to two decimal places—are identical for the N 1s and C 1s spectra.

$$F_\alpha = \left(1 - exp\left(\frac{-d_\beta}{\lambda_\beta}\right)\right) \cdot exp\left(\frac{-d_\alpha}{\lambda_\alpha}\right) \cdot \sum_{k=1}^{n-1}\left(1 + \left[exp\left(\frac{-d_\alpha}{\lambda_\alpha}\right) \cdot exp\left(\frac{-d_\beta}{\lambda_\beta}\right)\right]^k\right), \quad (1)$$

$$F_\beta = \left(1 - exp\left(\frac{-d_\alpha}{\lambda_\alpha}\right)\right) \cdot \sum_{k=1}^{n-1}\left(1 + \left[exp\left(\frac{-d_\alpha}{\lambda_\alpha}\right) \cdot exp\left(\frac{-d_\beta}{\lambda_\beta}\right)\right]^k\right), \quad (2)$$

where $F_{\alpha,\beta}$ are the transmission factors for photoelectrons emitted from chromium and carbon layers, respectively, which describe attenuation of photoelectrons intensity due to inelastic scattering ($F<1$), $d_{\alpha,\beta}$ are the thicknesses of the chromium and carbon layers, respectively, $\lambda_{\alpha,\beta}$ are the calculated mean free paths in the chromium and carbon layers, respectively, $k$ is the period index starting the numeration from the second period from the surface, and $n$ is the number of periods in the multilayer system.

**Table 3.** Calculated values of factor F (eq. (1)) and experimental values of the intensity of components $N_1$ in the N 1s spectra and $C_1$ in the C 1s spectra (fraction of the total integrated intensity of the respective spectra), normalized to the corresponding factor F. Such normalization accounts for different effect of inelastic scattering of photoelectrons and it brings the intensities to the same effective thicknesses of Cr and C layers.

| System number (See Figure 5) | F | Normalized experimental intensity, % | |
| --- | --- | --- | --- |
| | | **N 1s** | **C 1s** |
| 1 | 0.79 | 31.9 | 25.1 |
| 2 | 0.61 | 13.4 | 5.9 |
| 3 | 0.77 | 26.1 | 6.1 |
| 4 | 0.79 | 32.7 | 7.3 |

## *X-ray reflectometry*

To evaluate in detail the effect of nitriding the carbon layer— including the layer passivation process—X-ray reflectivity curves were measured for $[Cr/C]_{200}$, $[Cr/C:N]_{200}$, and $[Cr/C_{pass}]_{200}$ multilayer mirrors, both at the Cu Kα wavelength and at the operating wavelength of 4.47 nm (Figure 6). The reflection curves measured at both wavelengths were fitted jointly for each multilayer system to determine the parameters of the multilayer structures: the period (the combined thickness of the two layers), the individual layer thicknesses, the effective densities, and the widths of the transition regions at the interfaces. During the fitting process, the parameter $\sigma$ was treated as an effective measure of the width of the transition region at each interface. This parameter accounts for the smoothing of the dielectric permittivity profile, which arises from both the geometric roughness of the interface and the interdiffusion (mixing) of the layer materials. Table 4 presents the structural parameters derived for the synthesized mirrors. To account for surface contamination, a $C_{0.9}O_{0.1}$ layer was included in the model. In addition, a silicon substrate with a density of 2.2 $g/cm^3$ was incorporated into each model. In the multilayer structure models featuring a nitrided and passivated nitrogen-containing layer, a $C_{0.9}N_{0.1}$ layer was used to simulate a metastable amorphous a-$CN_x$ phase.

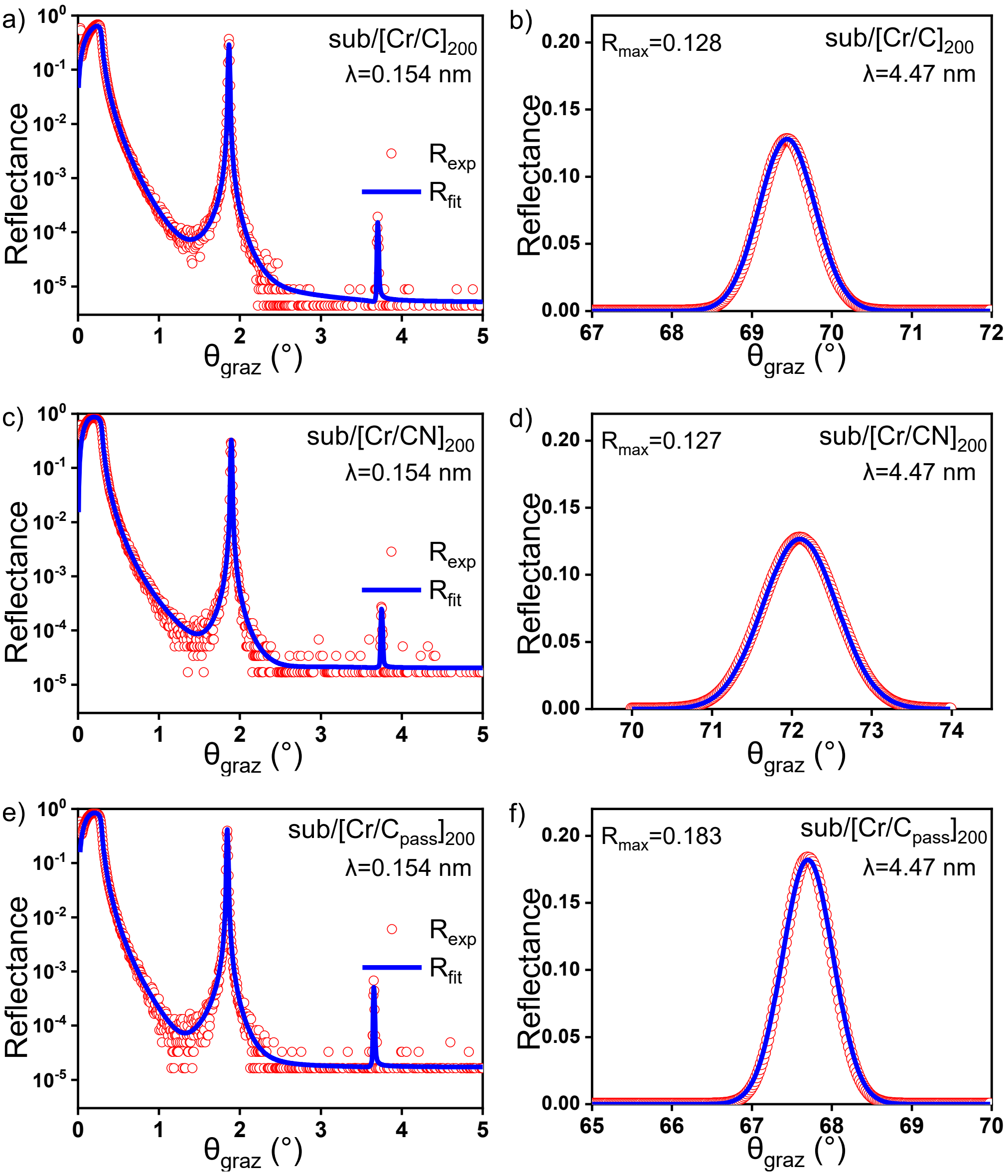

**Figure 6**. Experimental and fitted reflection curves for systems $[Cr/C]_{200}$, $[Cr/C:N]_{200}$ and $[Cr/C_{pass}]_{200}$ measured at the Cu Kα wavelength (a, c, e) and at the operating wavelength of 4.47 nm (b, e, f).

As shown by the presented data (Table 4), the thickness of the interfacial transition region in the carbon/chromium system after nitridation is significantly smaller than that in the as-deposited multilayer structure. However, in a composite model accounting for carbon passivation, this thickness becomes comparable to that of the carbon layer itself. Experimental reflectance data also demonstrate that complete nitridation of the carbon layer does not improve the system's reflectivity. In contrast, surface passivation at the same nitrogen partial pressure increases the mirror reflectance to 18%, which is in good agreement with previous studies [12]. The obtained optical characteristics confirm the inefficiency of complete nitridation of the carbon layer, as it leads to the substitution of chromium carbides with chromium nitrides. At the same time, the formation of chromium nitride at the interface with the passivated carbon surface suppresses carbide formation while having virtually no effect on the optical properties of the interlayer.

**Table 4.** Parameters of the model for fitting experimental reflection curves for systems $[Cr/C]_{200}$, $[Cr/C:N]_{200}$ and $[Cr/C_{pass}]_{200}$ with barrier C layer: t — thickness of layer, σ — interface width (roughness + diffusion zone) for the top layer this is the surface roughness, ρ — the density of the layer material.

| Sample | Layer | N | t, nm | σ, nm | ρ, $g/cm^3$ |
|---|---|---|---|---|---|
| Cr/C | $C_{0.9}O_{0.1}$ | 1 | 0.65 | 0.55 | 2.04 |
| | C | | 0.97 | 0.84 | 2.03 |
| | $Cr_2O_3$ | | 1.30 | 0.65 | 5.22 |
| | Cr | | 0.28 | 0.05 | 6.54 |
| | C | 199 | 1.34 | 0.42 | 2.03 |
| | Cr | | 1.05 | 0.43 | 6.54 |
| Cr/C:N | $C_{0.9}O_{0.1}$ | 1 | 0.80 | 0.42 | 2.47 |
| | $C_{0.9}N_{0.1}$ | | 0.75 | 0.15 | 2.00 |
| | $Cr_2O_3$ | | 1.00 | 0.77 | 5.22 |
| | Cr | | 0.57 | 0.05 | 6.48 |
| | $C_{0.9}N_{0.1}$ | 199 | 1.24 | 0.29 | 2.00 |
| | Cr | | 1.13 | 0.32 | 6.48 |
| $Cr/C_{pass}$ | $C_{0.9}O_{0.1}$ | 1 | 1.14 | 0.64 | 2.48 |
| | $C_{0.9}N_{0.1}$ | | 0.19 | 0.16 | 2.00 |
| | C | | 0.58 | 0.51 | 2.03 |
| | $Cr_2O_3$ | | 1.00 | 0.87 | 5.22 |
| | Cr | | 0.59 | 0.05 | 6.47 |
| | $C_{0.9}N_{0.1}$ | 199 | 0.28 | 0.27 | 2.00 |
| | C | | 1.01 | 1.01 | 2.03 |
| | Cr | | 1.14 | 0.29 | 6.47 |

## Conclusions

Supplying nitrogen only during carbon deposition strongly suppresses the formation of chromium carbides at the interfaces of Cr/C multilayers: after correction for photoelectron attenuation, the $Cr_xC$ fraction in the C 1s spectra falls from about 25% at $φ(N_2) = 5\%$ to 6–7% at $φ(N_2) = 10\%$. Nitrogen is bound in the spacer as C=N–C and C–N sites ($N_2$ and $N_3$ components in N 1s spectra at 398.6 and 400.1 eV, respectively), while a $Cr_2N$-related $N_1$ component appears at 397.2 eV. Since the carbide signal decreases much more strongly than the nitride signal grows, the nitrogen-modified carbon matrix itself, and not only an interfacial nitride barrier, limits the Cr–C reaction. At a fixed nitrogen fraction, increasing the carbon thickness from 1.1 to 2.6 nm reduces the attenuation-corrected $Cr_2N$ component fraction from about 32% to 13%, i.e. nitrogen is increasingly consumed in the spacer bulk and less of it reaches the metal interface. Nitriding simultaneously suppresses the $Cr_2O_3$ contribution of the top Cr layer, so that the modified spacer also acts as a barrier against oxygen in-diffusion from the atmosphere. Reflectometry shows that this chemical reconfiguration narrows the transition regions from $\sigma \approx 0.42–0.43$ to 0.29–0.32 nm but does not increase the measured reflectance at 4.47 nm, since the entire spacer is converted into a-$CN_x$ and its optical constants change accordingly, whereas post-deposition passivation, which confines nitrogen to a ~0.3 nm interfacial region, raises the reflectance to 18%. The optical benefit of nitrogen is therefore determined by its localization: nitrogen confined to a sub-nanometre interfacial region suppresses carbide formation while leaving the spacer optically almost unchanged, whereas nitriding the whole spacer trades interface sharpness against optical contrast.

## Funding sources

Russian Science Foundation Grant No. 26-12-00065

## Acknowledgements

This work was supported by the Russian Science Foundation (RSF), grant No. 26-12-00065. The authors express their sincere gratitude to the staff of the “Centre for X-ray Diffraction Studies” and “Centre for Physical Methods of Surface Investigation” at the Research Park of Saint Petersburg State University for assistance with XRD, XRR and XPS measurements. The authors also gratefully acknowledge the National Research Centre “Kurchatov Institute” for providing access to the ESCA laboratory equipment and for their valuable technical support.

## References

[1] B.J. MacGowan, S. Maxon, P.L. Hagelstein, C.J. Keane, R.A. London, D.L. Matthews, M.D. Rosen, J.H. Scofield, D.A. Whelan, Demonstration of soft x-ray amplification in nickel-like ions, Phys. Rev. Lett. 59 (1987) 2157–2160. https://doi.org/10.1103/PhysRevLett.59.2157.

[2] H. Daido, K. Murai, J. Zhang, Y. You, S. Ninomiya, T. Imani, Y. Gu, R. Kodama, M. Takagi, Y. Kato, Nickellike soft-x-ray lasing at the wavelengths between 14 and 79 nm, Opt. Lett. 21 (1996) 958. https://doi.org/10.1364/OL.21.000958.

[3] H. Daido, Y. Kato, K. Murai, S. Ninomiya, R. Kodama, G. Yuan, Y. Oshikane, M. Takagi, H. Takabe, F. Koike, Efficient Soft X-Ray Lasing at 6 to 8 nm with Nickel-like Lanthanide Ions, Phys. Rev. Lett. 75 (1995) 1074–1077. https://doi.org/10.1103/PhysRevLett.75.1074.

[4] C. Montcalm, P.A. Kearney, J.M. Slaughter, B.T. Sullivan, M. Chaker, H. Pépin, C.M. Falco, Survey of Ti-, B-, and Y-based soft x-ray–extreme ultraviolet multilayer mirrors for the 2- to 12-nm wavelength region, Appl. Opt. 35 (1996) 5134. https://doi.org/10.1364/AO.35.005134.

[5] I.A. Artyukov, Y. Bugayev, O.Yu. Devizenko, R.M. Feschenko, Y.S. Kasyanov, V. V. Kondratenko, S.A. Romanova, S. V. Saveliev, F. Schäfers, T. Feigl, Y.A. Uspenski, A. V. Vinogradov, Carbon window soft x-ray imaging using multilayer optics, in: Soft X-Ray Lasers and Applications VI, SPIE, 2005: p. 59190E. https://doi.org/10.1117/12.620037.

[6] I.A. Artyukov, R.M. Feschenko, A.V. Vinogradov, Ye.A. Bugayev, O.Y. Devizenko, V.V. Kondratenko, Yu.S. Kasyanov, T. Hatano, M. Yamamoto, S.V. Saveliev, Soft X-ray imaging of thick carbon-based materials using the normal incidence multilayer optics, Micron 41 (2010) 722–728. https://doi.org/10.1016/j.micron.2010.06.011.

[7] S.S. Andreev, M.M. Barysheva, Yu.A. Vainer, P.K. Gaikovich, D.E. Pariev, A.E. Pestov, N.N. Salashchenko, N.I. Chkhalo, Multilayer X-ray mirrors for the (4.4–5)-nm carbon-window spectral region, Crystallography Reports 58 (2013) 505–508. https://doi.org/10.1134/S1063774513030036.

[8] I. Kopylets, O. Devizenko, E. Zubarev, V. Kondratenko, I. Artyukov, A. Vinogradov, O. Penkov, Short-Period Multilayer X-ray Mirrors for “Water” and “Carbon Windows” Wavelengths, J. Nanosci. Nanotechnol. 19 (2019) 518–531. https://doi.org/10.1166/jnn.2019.16471.

[9] T. Ma, H. Chen, P.K. Patel, M.B. Schneider, M.A. Barrios, D.T. Casey, H.-K. Chung, B.A. Hammel, L.F. Berzak Hopkins, L.C. Jarrott, S.F. Khan, B. Lahmann, R. Nora, M.J. Rosenberg, A. Pak, S.P. Regan, H.A. Scott, H. Sio, B.K. Spears, C.R. Weber, Development of a krypton-doped gas symmetry capsule platform for x-ray spectroscopy of implosion cores on the NIF, Review of Scientific Instruments 87 (2016). https://doi.org/10.1063/1.4960753.

[10] S. Yi, H. Si, K. Fang, Z. Fang, J. Wu, R. Qi, X. Yuan, Z. Zhang, Z. Wang, High-resolution dual-energy sixteen-channel Kirkpatrick–Baez microscope for ultrafast laser plasma diagnostics, Journal of the Optical Society of America B 39 (2022) A61. https://doi.org/10.1364/JOSAB.444438.

[11] S. Deng, H. Qi, K. Yi, Z. Fan, J. Shao, Effect of defects on the reflectivity of Cr/C multilayer soft X-ray mirror at 4.48nm, Appl. Surf. Sci. 255 (2009) 7434–7438. https://doi.org/10.1016/j.apsusc.2009.04.014.

[12] R.A. Shaposhnikov, V.N. Polkovnikov, S.A. Garaknin, N.I. Chkhalo, M.M. Barysheva, Highly reflective Cr/C-based multilayer X-ray mirrors for the wavelength $\lambda = 4.47$ nm, Opt. Lett. 51 (2026) 1049. https://doi.org/10.1364/OL.584623.

[13] S. Bajt, J.B. Alameda, Jr., T.W. Barbee, W.M. Clift, J.A. Folta, B.B. Kaufmann, E. Spiller, Improved reflectance and stability of Mo-Si multilayers, Optical Engineering 41 (2002) 1797. https://doi.org/10.1117/1.1489426.

[14] Ii. Nedelcu, R.W.E. Van De Kruijs, A.E. Yakshin, F. Bijkerk, Microstructure of Mo/Si multilayers with B4C diffusion barrier layers, Appl. Opt. 48 (2009) 155–160. https://doi.org/10.1364/AO.48.000155.

[15] T. Feigl, H. Lauth, S. Yulin, N. Kaiser, Heat resistance of EUV multilayer mirrors for long-time applications, Microelectron. Eng. 57–58 (2001) 3–8. https://doi.org/10.1016/S0167-9317(01)00530-5.

[16] N.I. Chkhalo, S.A. Churin, A.E. Pestov, N.N. Salashchenko, Yu.A. Vainer, M. V. Zorina, Roughness measurement and ion-beam polishing of super-smooth optical surfaces of fused quartz and optical ceramics, Opt. Express 22 (2014) 20094. https://doi.org/10.1364/OE.22.020094.

[17] J. Birch, T. Joelsson, F. Eriksson, N. Ghafoor, L. Hultman, Single crystal CrN/ScN superlattice soft X-ray mirrors: Epitaxial growth, structure, and properties, Thin Solid Films 514 (2006) 10–19. https://doi.org/10.1016/j.tsf.2006.02.011.

[18] Y. Wang, Q. Huang, Q. Yi, I. V. Kozhevnikov, R. Qi, M. Wen, P. Jonnard, J. Zhang, A. Giglia, Z. Zhang, Z. Wang, Nitridated Pd/$B_4C$ multilayer mirrors for soft X-ray region: internal structure and aging effects, Opt. Express 25 (2017) 7749. https://doi.org/10.1364/OE.25.007749.

[19] E.O. Filatova, S.S. Sakhonenkov, A.V. Solomonov, R.M. Smertin, V.N. Polkovnikov, Increasing the thermal stability of a Cr/Sc multilayer by nitriding, Appl. Surf. Sci. 644 (2024) 158791. https://doi.org/10.1016/j.apsusc.2023.158791.

[20] E. Meltchakov, B. Capitanio, S. de Rossi, I. Papagiannouli, P. Mercère, F. Delmotte, Optimization of Cr/Sc-based multilayer mirrors for water window soft x-rays, Opt. Lett. 49 (2024) 3420. https://doi.org/10.1364/OL.523431.

[21] P. Croce, L. Névot, Étude des couches minces et des surfaces par réflexion rasante, spéculaire ou diffuse, de rayons X, Revue de Physique Appliquée 11 (1976) 113–125. https://doi.org/10.1051/rphysap:01976001101011300.

[22] A.R.J. Nelson, S.W. Prescott, *refnx* : neutron and X-ray reflectometry analysis in Python, J. Appl. Crystallogr. 52 (2019) 193–200. https://doi.org/10.1107/S1600576718017296.

[23] C. Sleigh, A.P. Pijpers, A. Jaspers, B. Coussens, R.J. Meier, On the determination of atomic charge via ESCA including application to organometallics, J. Electron Spectros. Relat. Phenomena 77 (1996) 41–57. https://doi.org/10.1016/0368-2048(95)02392-5.

[24] M. Detroye, F. Reniers, C. Buess-Herman, J. Vereecken, AES–XPS study of chromium carbides and chromium iron carbides, Appl. Surf. Sci. 144–145 (1999) 78–82. https://doi.org/10.1016/S0169-4332(98)00769-7.

[25] A. Lippitz, Th. Hübert, XPS investigations of chromium nitride thin films, Surf. Coat. Technol. 200 (2005) 250–253. https://doi.org/10.1016/j.surfcoat.2005.02.091.

[26] M.C. Biesinger, Accessing the robustness of adventitious carbon for charge referencing (correction) purposes in XPS analysis: Insights from a multi-user facility data review, Appl. Surf. Sci. 597 (2022) 153681. https://doi.org/10.1016/j.apsusc.2022.153681.

[27] K. Artyushkova, Misconceptions in interpretation of nitrogen chemistry from x-ray photoelectron spectra, Journal of Vacuum Science & Technology A 38 (2020). https://doi.org/10.1116/1.5135923.

[28] J.F.. Moulder, Jill. Chastain, Handbook of x-ray photoelectron spectroscopy : a reference book of standard spectra for identification and interpretation of XPS data, Physical Electronics Division, Perkin-Elmer Corp., 1992.

[29] M.C. Biesinger, B.P. Payne, A.P. Grosvenor, L.W.M. Lau, A.R. Gerson, R.St.C. Smart, Resolving surface chemical states in XPS analysis of first row transition metals, oxides and hydroxides: Cr, Mn, Fe, Co and Ni, Appl. Surf. Sci. 257 (2011) 2717–2730. https://doi.org/10.1016/j.apsusc.2010.10.051.

[30] K. Petkov, V. Krastev, Ts. Marinova, XPS analysis of thin chromium films, Surface and Interface Analysis 18 (1992) 487–490. https://doi.org/10.1002/sia.740180705.

[31] T. Jiang, I. Odnevall Wallinder, G. Herting, Chemical Stability of Chromium Carbide and Chromium Nitride Powders Compared with Chromium Metal in Synthetic Biological Solutions, ISRN Corrosion 2012 (2012) 1–10. https://doi.org/10.5402/2012/379697.

[32] C. Boonruang, W. Sanumang, Effect of nano-grain carbide formation on electrochemical behavior of 316L stainless steel, Sci. Rep. 11 (2021). https://doi.org/10.1038/s41598-021-91958-x.

[33] S. Groudeva-Zotova, R.G. Vitchev, B. Blanpain, Phase composition of Cr-C thin films deposited by a double magnetron sputtering system, Surface and Interface Analysis 30 (2000) 544–548. https://doi.org/10.1002/1096-9918(200008)30:1<544::AID-SIA814>3.0.CO;2-7.

[34] H. Li, Y. Xie, H. Wang, Z. Qian, P. Cao, W. Zhang, Facile formation of a thin chromium carbide coating on diamond particles via quaternary molten salt, J. Alloys Compd. 928 (2022). https://doi.org/10.1016/j.jallcom.2022.167142.

[35] M.D. Healy, D.C. Smith, R.R. Rubiano, N.E. Elliott, R.W. Springer, Use of Tetraneopentylchromium as a Precursor for the Organometallic Chemical Vapor Deposition of Chromium Carbide: A Reinvestigation, Chemistry of Materials 6 (1994) 448–453. https://doi.org/10.1021/cm00040a019.

[36] G. Greczynski, D. Primetzhofer, L. Hultman, Reference binding energies of transition metal carbides by core-level x-ray photoelectron spectroscopy free from Ar + etching artefacts, Appl. Surf. Sci. 436 (2018) 102–110. https://doi.org/10.1016/j.apsusc.2017.11.264.

[37] A. Michau, F. Maury, F. Schuster, R. Boichot, M. Pons, E. Monsifrot, Chromium carbide growth at low temperature by a highly efficient DLI-MOCVD process in effluent recycling mode, Surf. Coat. Technol. 332 (2017) 96–104. https://doi.org/10.1016/j.surfcoat.2017.06.077.

[38] M. Javid, A. Abbas, A. Farid, H. Xu, K.A. Sammed, M. Irfan, A. Rauf, X. Dong, L. Pan, Arc discharge process for in-situ growth of thermally stable single-phase Cr3C2@C NCs for photocatalytic applications, J. Mater. Res. 37 (2022) 909–922. https://doi.org/10.1557/s43578-022-00493-6.

[39] K. Jin, Y. Jia, Z. Zhao, W. Song, S. Wang, C. Guan, Synthesis of chromium carbide nanopowders by microwave heating and their composition and microstructure change under gamma ray irradiation, Molecules 24 (2019). https://doi.org/10.3390/molecules24010016.

[40] M. Andersson, J. Högström, S. Urbonaite, A. Furlan, L. Nyholm, U. Jansson, Deposition and characterization of magnetron sputtered amorphous Cr-C films, in: Vacuum, 2012: pp. 1408–1416. https://doi.org/10.1016/j.vacuum.2012.01.021.

[41] K. Nygren, M. Samuelsson, A. Flink, H. Ljungcrantz, Å. Kassman Rudolphi, U. Jansson, Growth and characterization of chromium carbide films deposited by high rate reactive magnetron sputtering for electrical contact applications, Surf. Coat. Technol. 260 (2014) 326–334. https://doi.org/10.1016/j.surfcoat.2014.06.069.

[42] T. Xu, S. Yang, J. Lu, Q. Xue, J. Li, W. Guo, Y. Sun, Characterization of nanocrystalline diamond films implanted with nitrogen ions, Diam. Relat. Mater. 10 (2001) 1441–1447. https://doi.org/10.1016/S0925-9635(00)00500-8.

[43] J.R. Rani, J. Lim, J. Oh, D. Kim, D. Lee, J.-W. Kim, H.S. Shin, J.H. Kim, S.C. Jun, Substrate and buffer layer effect on the structural and optical properties of graphene oxide thin films, RSC Adv. 3 (2013) 5926. https://doi.org/10.1039/c3ra00028a.

[44] M.K. Rabchinskii, A.T. Dideikin, D.A. Kirilenko, M. V. Baidakova, V. V. Shnitov, F. Roth, S. V. Konyakhin, N.A. Besedina, S.I. Pavlov, R.A. Kuricyn, N.M. Lebedeva, P.N. Brunkov, A.Ya. Vul’, Facile reduction of graphene oxide suspensions and films using glass wafers, Sci. Rep. 8 (2018) 14154. https://doi.org/10.1038/s41598-018-32488-x.

[45] L. Chen, Z. Xu, J. Li, B. Zhou, M. Shan, Y. Li, L. Liu, B. Li, J. Niu, Modifying graphite oxide nanostructures in various media by high-energy irradiation, RSC Adv. 4 (2014) 1025–1031. https://doi.org/10.1039/C3RA46203J.

[46] J.P. Perdew, K. Burke, M. Ernzerhof, Generalized Gradient Approximation Made Simple, Phys. Rev. Lett. 77 (1996) 3865–3868. https://doi.org/10.1103/PhysRevLett.77.3865.

[47] A. Jain, S.P. Ong, G. Hautier, W. Chen, W.D. Richards, S. Dacek, S. Cholia, D. Gunter, D. Skinner, G. Ceder, K.A. Persson, Commentary: The Materials Project: A materials genome approach to accelerating materials innovation, APL Mater. 1 (2013) 011002. https://doi.org/10.1063/1.4812323.

[48] M.K. Horton, P. Huck, R.X. Yang, J.M. Munro, S. Dwaraknath, A.M. Ganose, R.S. Kingsbury, M. Wen, J.X. Shen, T.S. Mathis, A.D. Kaplan, K. Berket, J. Riebesell, J. George, A.S. Rosen, E.W.C. Spotte-Smith, M.J. McDermott, O.A. Cohen, A. Dunn, M.C. Kuner, G.-M. Rignanese, G. Petretto, D. Waroquiers, S.M. Griffin, J.B. Neaton, D.C. Chrzan, M. Asta, G. Hautier, S. Cholia, G. Ceder, S.P. Ong, A. Jain, K.A. Persson, Accelerated data-driven materials science with the Materials Project, Nat. Mater. 24 (2025) 1522–1532. https://doi.org/10.1038/s41563-025-02272-0.

[49] E. Forniés, R. Escobar Galindo, O. Sánchez, J.M. Albella, Growth of CrNx films by DC reactive magnetron sputtering at constant N2/Ar gas flow, Surf. Coat. Technol. 200 (2006) 6047–6053. https://doi.org/10.1016/j.surfcoat.2005.09.020.

[50] A. Garzon-Fontecha, H.A. Castillo, E. Restrepo-Parra, W. De La Cruz, The role of the nitrogen flow rate on the transport properties of CrN thin films produced by DC magnetron sputtering, Surf. Coat. Technol. 334 (2018) 98–104. https://doi.org/10.1016/j.surfcoat.2017.11.009.

[51] Y. He, K. Gao, H. Yang, X. Pang, A.A. Volinsky, Nitrogen effects on structure, mechanical and thermal fracture properties of CrN films, Ceram. Int. 47 (2021) 30729–30740. https://doi.org/10.1016/j.ceramint.2021.07.252.

[52] B. Gui, H. Zhou, X. Liu, K. Zhang, H. Hu, L. Yang, Y. Zhang, Influence of N2 flow rate on microstructure and properties of CrNx ceramic films prepared by MPP technique at low temperature, Ceram. Int. 47 (2021) 20875–20884. https://doi.org/10.1016/j.ceramint.2021.04.086.

[53] M. Romand, M. Roubin, ESCA studies of chromium and vanadium nitrides, Analusis 4 (1976) 308–312.

[54] O. Nishimura, K. Yabe, M. Iwaki, X-ray photoelectron spectroscopy studies of high-dose nitrogen ion implanted-chromium: a possibility of a standard material for chemical state analysis, J. Electron Spectros. Relat. Phenomena 49 (1989) 335–342. https://doi.org/10.1016/0368-2048(89)85021-2.

[55] I. Milošev, H.-H. Strehblow, B. Navinšek, P. Panjan, Chromium Nitride by XPS, Surface Science Spectra 5 (1998) 138–144. https://doi.org/10.1116/1.1247871.

[56] Y.U.M. Shulga, V.N. Troitskii, M.I. Aivazov, Y.U.G. Borodko, X-ray photo-electron spectra of the mononitrides of Sc, Ti, V and Cr, Zh. Neorg. Khim. 21 (1976) 2621–2624.

[57] M. Johansson, Growth of CNx/BN:C multilayer films by magnetron sputtering, Thin Solid Films 360 (2000) 17–23. https://doi.org/10.1016/S0040-6090(99)00950-5.

[58] D.M. Teter, R.J. Hemley, Low-Compressibility Carbon Nitrides, Science. 271 (1996) 53–55. https://doi.org/10.1126/science.271.5245.53.

[59] M. Wen, Q. Huang, S. Ma, W. Li, R. She, J. Peng, A. Giglia, I. V. Kozhevnikov, H. Feng, Z. Zhang, Z. Wang, Improvement of interface structure and polarization performance of Co/C multilayers by incorporation of nitrogen, Opt. Express 24 (2016) 27166. https://doi.org/10.1364/OE.24.027166.

[60] J. Peng, Z. Ouyang, Microstructure and Stress of Ni/C Multilayer Films Prepared by Reactive Sputtering, Coatings 12 (2022) 1718. https://doi.org/10.3390/coatings12111718.

[61] E. Cappelli, S. Orlando, D.M. Trucchi, A. Bellucci, V. Valentini, A. Mezzi, S. Kaciulis, Carbon nitride films by RF plasma assisted PLD: Spectroscopic and electronic analysis, Appl. Surf. Sci. 257 (2011) 5175–5180. https://doi.org/10.1016/j.apsusc.2010.12.065.

[62] H. Dai, X. Gao, E. Liu, Y. Yang, W. Hou, L. Kang, J. Fan, X. Hu, Synthesis and characterization of graphitic carbon nitride sub-microspheres using microwave method under mild condition, Diam. Relat. Mater. 38 (2013) 109–117. https://doi.org/10.1016/j.diamond.2013.06.012.

[63] I. Bertóti, M. Mohai, K. László, Surface modification of graphene and graphite by nitrogen plasma: Determination of chemical state alterations and assignments by quantitative X-ray photoelectron spectroscopy, Carbon N. Y. 84 (2015) 185–196. https://doi.org/10.1016/j.carbon.2014.11.056.

[64] S. Kabir, K. Artyushkova, A. Serov, B. Kiefer, P. Atanassov, Binding energy shifts for nitrogen-containing graphene-based electrocatalysts – experiments and DFT calculations, Surface and Interface Analysis 48 (2016) 293–300. https://doi.org/10.1002/sia.5935.

[65] I. Matanovic, K. Artyushkova, M.B. Strand, M.J. Dzara, S. Pylypenko, P. Atanassov, Core Level Shifts of Hydrogenated Pyridinic and Pyrrolic Nitrogen in the Nitrogen-Containing Graphene-Based Electrocatalysts: In-Plane vs Edge Defects, The Journal of Physical Chemistry C 120 (2016) 29225–29232. https://doi.org/10.1021/acs.jpcc.6b09778.

[66] N. Hellgren, R.T. Haasch, S. Schmidt, L. Hultman, I. Petrov, Interpretation of X-ray photoelectron spectra of carbon-nitride thin films: New insights from in situ XPS, Carbon N. Y. 108 (2016) 242–252. https://doi.org/10.1016/j.carbon.2016.07.017.

[67] P.J. Cumpson, M.P. Seah, Elastic Scattering Corrections in AES and XPS. II. Estimating Attenuation Lengths and Conditions Required for their Valid Use in Overlayer/Substrate Experiments, Surface and Interface Analysis 25 (1997) 430–446. https://doi.org/10.1002/(SICI)1096-9918(199706)25:6<430::AID-SIA254>3.0.CO;2-7.

[68] B. Lesiak, A. Jablonski, Z. Prussak, P. Mrozek, Experimental determination of the inelastic mean free path of electrons in solids, Surf. Sci. 223 (1989) 213–232. https://doi.org/10.1016/0039-6028(89)90735-8.

[69] S.S. Sakhonenkov, E.O. Filatova, A.U. Gaisin, S.A. Kasatikov, A.S. Konashuk, R.S. Pleshkov, N.I. Chkhalo, Angle resolved photoelectron spectroscopy as applied to X-ray mirrors: An in depth study of Mo/Si multilayer systems, Physical Chemistry Chemical Physics 21 (2019) 25002–25010. https://doi.org/10.1039/c9cp04582a.

[70] S. Tanuma, C.J. Powell, D.R. Penn, Calculation of electron inelastic mean free paths (IMFPs) VII. Reliability of the TPP-2M IMFP predictive equation, Surface and Interface Analysis 35 (2003) 268–275. https://doi.org/10.1002/sia.1526.

[71] H. Shinotsuka, S. Tanuma, C.J. Powell, D.R. Penn, Calculations of electron inelastic mean free paths. XII. Data for 42 inorganic compounds over the 50 eV to 200 keV range with the full Penn algorithm, Surface and Interface Analysis 51 (2019) 427–457. https://doi.org/10.1002/sia.6598.